\documentclass[runningheads]{llncs}
\usepackage[T1]{fontenc}
\usepackage{lmodern}
\usepackage{placeins}
\usepackage{graphicx}
\usepackage{amsmath}
\usepackage{mathtools}
\usepackage{amssymb}
\usepackage{booktabs}
\usepackage{array}
\usepackage{bm}
\usepackage[table]{xcolor}
\usepackage{algorithm}
\usepackage{algorithmic}
\usepackage{tikz}
\usetikzlibrary{arrows.meta,positioning}
\usepackage[colorlinks=true,linkcolor=blue,citecolor=blue,urlcolor=blue]{hyperref}
\newcommand{\Wbar}{\overline{\bm W}}
\newcommand{\wbar}{\overline{\bm w}}
\newcommand{\Proj}{\bigl(\bm I-\tfrac1d\bm u\bm u^\top\bigr)}
\newcommand{\Tw}{\mathcal T}
\newcommand{\Attn}{\mathrm{Attn}}
\newcommand{\MoE}{\mathrm{MoE}}

\begin{document}

\title{Cryptanalytic Extraction of Multi-Layer Mixture-of-Experts Transformers}
\titlerunning{Cryptanalytic Extraction of MoE Transformers}
\author{Shi Tang\inst{1} \and
Zirui Chen\inst{2} \and
Jiaqi Zheng\inst{2} \and
Xiaoyang Dong\inst{2}}
\authorrunning{S. Tang et al.}
\institute{Shandong University, Qingdao, P. R. China\\
\email{shi.tang@mail.sdu.edu.cn}
\and
Tsinghua University, Beijing, P. R. China\\
\email{\{chenzr25, zhengjq23\}@mails.tsinghua.edu.cn}, \email{xiaoyangdong@tsinghua.edu.cn}}

\maketitle

\begin{abstract}
Cryptanalytic extraction recovers the parameters of a neural network from its answers to chosen queries.
Recent attacks reach multi-layer Transformers, mostly with dense feed-forward layers.
Many current language models instead use a mixture of experts (MoE),
where a router in every layer sends each token to a few of many experts.
The routing makes the output of the model discontinuous,
and each expert is used only on the inputs that select it.

\smallskip
We study the extraction of a multi-layer MoE Transformer
through an interface that accepts input embeddings and returns logits in float64.
When the input has a large norm, all layers read the same normalized input.
Crossing a routing boundary of one layer then changes the logits
by the difference of two experts of that layer, and at first order all other layers cancel.
We use these jumps to recover the router of every layer and the order of the layers,
then the neurons of the experts from the second derivatives of each jump,
and finally the attention layers.

\smallskip
We run the attack on tiny-mixtral-30m,
a public trained model with four MoE layers and eight experts per layer.
We recover all expert neurons, the routers, the attention maps and the readout.
On $100{,}352$ positions of TinyStories validation text,
the extracted model predicts the same next token as the original at $99.803\%$ of positions.
The true weights are used only to score the extracted model.

\end{abstract}

\section{Introduction}
\label{sec:intro}

The parameters of a language model are expensive to train,
and whoever holds a copy of them has white-box access to everything the model does.
A cryptanalytic extraction attack recovers a functionally equivalent copy of a neural network
from its answers to chosen queries~\cite{carlini2020cryptanalytic,jagielski2020high}.
Such attacks began with ReLU networks,
whose neurons reveal themselves at the inputs
where they switch on~\cite{carlini2020cryptanalytic,rolnick2020reverse,canales2024polynomial}.
They now reach multi-layer Transformers,
observed through the residual stream~\cite{lin2026deep,shen2026pythia}
or through the logits~\cite{tang2026gpt2}.

Many openly released language models are no longer dense.
They are mixtures of experts~\cite{jiang2024mixtral,dai2024deepseekmoe,deepseekai2024v3,yang2025qwen3,muennighoff2025olmoe,granite2024}.
In every layer, a router scores the input against $E$ experts,
keeps the $k$ experts with the highest scores,
and adds their outputs with weights~\cite{shazeer2017outrageously,lepikhin2021gshard,fedus2022switch}.
The router creates three difficulties for an extraction attack.
Its choices are discrete, so the logits jump when a choice changes,
and expansions and finite differences fail across the jump.
An expert is visible only on the inputs that select it.
And the choices of different layers combine:
a model with four layers that each choose $2$ of $8$ experts
can route an input in about $6\times10^5$ ways.

Extraction of dense Transformers recovers every layer, but these targets have no router.
Lin et al.\ extract random-weight Transformers from the residual stream~\cite{lin2026multilayer,lin2026deep}.
Shen et al.\ extract the trained Pythia-14M through the residual stream~\cite{shen2026pythia},
Zheng et al.\ recover most of it in half precision~\cite{zheng2026fp16},
and Tang and Wang extract GPT-2 small from its logits~\cite{tang2026gpt2}.
For mixtures of experts, Zhang et al.\ extract MoE networks with ReLU experts~\cite{zhang2026moe}.
They recover the router from the points where the output jumps.
Their networks have no attention, residual connections or normalization.
For a small Gemma-style MoE prototype,
a study with discrete tokens reports
that its probes do not recover the routing hyperplanes~\cite{ma2026gemma}.
This leaves open how to extract an MoE Transformer,
where the experts of all layers share one residual stream.

We use the routing discontinuities instead of avoiding them.
In a Transformer with RMSNorm~\cite{zhang2019rmsnorm}, scaling the input by a large $\lambda$
makes every layer read almost the same normalized input~\cite{konda2026identifiability,lin2026deep,tang2026gpt2}.
In this limit, the leading term of the logits is a sum with one term per layer.
When the input crosses a routing boundary of layer $\ell$,
only the term of layer $\ell$ changes, and it changes
by the difference of the two experts that swap.
The large input puts all layers into one wide layer,
and the routing boundaries cut it back into small pieces.

\paragraph{Contributions.}
We work in an idealized interface.
The attacker chooses continuous input vectors after the embedding layer, at large norms,
and reads logits computed in float64.
\begin{itemize}
\item In Section~\ref{sec:jump} we show that,
at first order in $1/\lambda$, a routing jump of one layer depends on no expert or attention parameter
outside the two experts that swap,
and we recover the router of every layer and the order of the layers from the positions of the jumps.
\item In Section~\ref{sec:experts} we recover SwiGLU experts from the second derivatives of the jumps,
and assemble every expert from the two boundaries on which it appears.
\item In Section~\ref{sec:eval} we run the complete attack, including attention (Section~\ref{sec:attn})
and the approximation of every limit in float64 (Section~\ref{sec:float}), on tiny-mixtral-30m.
We recover all $16{,}384$ expert neurons of its four layers,
and the extracted model agrees with the original on the next token
at $99.803\%$ of $100{,}352$ positions of TinyStories validation text.
\end{itemize}
Section~\ref{sec:setting} fixes the model and the attacker and gives an overview,
and Sections~\ref{sec:related} and~\ref{sec:limits} discuss related work and limitations.

\section{Setting and Overview}
\label{sec:setting}

\subsection{Model}
\label{sec:canonical}
The input is a sequence $\bm x_1,\ldots,\bm x_N\in\mathbb R^d$ of vectors after the embedding layer.
Let $\mathrm{RMS}_{\bm g}(\bm h)=\bm g\odot\bm h/\sqrt{\|\bm h\|^2/d+\epsilon}$.
The residual stream starts at $\bm h^{(0)}_t=\bm x_t$, and each layer $\ell=1,\ldots,L$ computes
\begin{align}
  \bm h'_t&=\bm h^{(\ell-1)}_t+\Attn^{(\ell)}_t\bigl(\mathrm{RMS}_{\bm g^{(\ell)}_1}(\bm h^{(\ell-1)}_{1:t})\bigr),\\
  \bm h^{(\ell)}_t&=\bm h'_t+\MoE^{(\ell)}\bigl(\mathrm{RMS}_{\bm g^{(\ell)}_2}(\bm h'_t)\bigr).
\end{align}
The output is the logit vector $F(\bm x_{1:N})=\bm W_U\,\mathrm{RMS}_{\bm g_f}(\bm h^{(L)}_N)\in\mathbb R^V$.
The attention layer has $H$ heads in $G$ groups that share keys and values~\cite{ainslie2023gqa},
with rotary position embeddings~\cite{su2024roformer}.
Each MoE layer has $E$ experts with $m$ SwiGLU neurons each~\cite{shazeer2020glu}.
The router computes scores $\bm s=\bm W_g\bm z$ and selects the set $S(\bm z)$ of the $k$ largest.
The selected experts are weighted by $w_i=e^{s_i}/\sum_{j\in S}e^{s_j}$, so that
\begin{align}
  \MoE(\bm z)&=\textstyle\sum_{i\in S(\bm z)}w_i(\bm z)\,E_i(\bm z),\\
  E_i(\bm z)&=\textstyle\sum_{n=1}^{m}(\bm W^{i}_2)_{:,n}\,\mathrm{SiLU}\bigl((\bm W^{i}_1)_{n,:}\bm z\bigr)\,(\bm W^{i}_3)_{n,:}\bm z.
\end{align}
This is the Mixtral architecture~\cite{jiang2024mixtral}, which has no biases.

Different parameter sets can give the same logits, so the attack recovers one representative.
Each RMSNorm gain is folded into the matrices that read its output,
for example $\Wbar_U=\bm W_U\operatorname{diag}(\bm g_f)$
and $\Wbar_g=\bm W_g\operatorname{diag}(\bm g_2)$,
and similarly $\Wbar_1$ and $\Wbar_3$ for the input rows of the experts.
Adding one common row to all rows of $\Wbar_g$ changes no score difference,
experts within a layer and neurons within an expert can be relabeled,
and scaling $(\bm W_3)_{n,:}$ by $c\neq0$ and $(\bm W_2)_{:,n}$ by $1/c$ changes nothing.
For attention we recover, for each head $h$ in group $g(h)$,
the value--output map $\bm U_h=\bm W_O^h\Wbar{}_V^{g(h)}$
and the score forms $\bm B_{h,\Delta}=\Wbar{}_Q^{h\top}\bm R_\Delta\Wbar{}_K^{g(h)}/\sqrt{d_h}$,
where $\bm R_\Delta$ is the rotary rotation for relative offset $\Delta$.
We do not prove that there are no other symmetries.
The extraction is approximate, so we report relative errors of each component and of the logits.

\subsection{Attacker}
\label{sec:attacker}
In each query the attacker chooses $\bm x_{1:N}$
and receives $F(\bm x_{1:N})$, computed by a forward pass in float64.
The attacker knows the hyperparameters
$L$, $d$, $H$, $G$, $E$, $k$, $m$ and $\epsilon$,
the rotary base and the routing rule, but no parameter.
The embedding table lies before the interface and is not recovered.
Hence the extracted copy takes embeddings as input, not tokens.
The goal of the attacker is a set of parameters in the canonical form above
whose forward pass reproduces $F$.
We judge success by two measures on real token embeddings,
the relative error of the logits and the agreement of the predicted next token.
For each component we also report its relative error against the true parameters.

This interface is stronger than what deployed services offer.
It is still useful for two reasons.
A step that fails here also fails behind a more restricted interface.
In addition, some inference servers can accept input embeddings in place of tokens
when the operator enables it~\cite{vllm2026promptembeds},
although they do not compute in float64.
We attack no deployed service.

\subsection{Overview}
\label{sec:overview}
The attack reads the router from \emph{where} the logits jump,
and reads the experts from \emph{how much} they jump.
Query $F(\lambda\bm u)$ with $\|\bm u\|^2=d$ and large $\lambda$.
The residual stream is then $\lambda\bm u$ plus a bounded term,
so every layer normalizes it to almost $\bm u$.
The coefficient of $1/\lambda$ in the logits, which we call $\bm F_1(\bm u)$,
is a sum of the outputs of all sublayers on the same input $\bm u$.
In this sum the model looks like one wide layer.
The order of the layers is lost at this order, and it reappears only in the next coefficient.

The routers of all layers also read $\bm u$,
so every routing boundary is a hyperplane through the origin.
Crossing the boundary between experts $a$ and $b$ of layer $\ell$ changes only one term of the sum,
and $\bm F_1$ jumps by $w\,(E_a-E_b)(\bm u)$ seen through the readout,
where $w$ is the routing weight that the two experts share on the boundary.
A jump is therefore a dense network with $2m$ neurons,
and the hyperplane on which it occurs tells which layer it belongs to.
Compared with the attack on dense GPT-2 small~\cite{tang2026gpt2},
the neurons no longer have to be assigned to layers from second-order terms,
since the boundary already says which layer.
Instead each neuron must be assigned to one of the two experts of its jump,
and a SwiGLU neuron has two input rows where a GELU neuron has one.
The price is that the router must be recovered first,
and that every query has to stay on a known side of all other boundaries.

Algorithm~\ref{alg:attack} summarizes the attack.
The readout is recovered first, because every later step observes the model through it.
The router comes next, because its boundaries say where the jumps are
and which queries stay inside one routing region.
The layer order follows from a second-order effect, before any expert is known.
The experts are recovered from the jumps, one boundary at a time,
and each expert is assembled from the two boundaries on which it appears.
Attention needs sequences of several positions and is recovered last.
We call a step exact when it follows from an identity or a linear solve under the assumptions
of Appendix~\ref{app:assumptions},
numerical when it is a search whose output is checked by a residual,
and local when it is a fit that converges from a nearby start.
The readout, the grouping and labeling of the boundaries, the router rows, the layer order
and the merging of the two faces of an expert are exact.
Locating the boundaries, finding the rank-one matrices of a jump
and separating the attention heads are numerical.
The scales of the neurons, the refinement of each face and the fit of the attention scores are local.

\begin{algorithm}[t]
\caption{Extraction of an MoE Transformer from its logits}
\label{alg:attack}
\begin{algorithmic}[1]
\STATE Recover $\Wbar_U$ from $\bm F_0$, and read $\bm F_1$ by extrapolation in $\lambda$
\STATE Locate routing boundaries along great circles and fit their normals
\STATE Group the normals by layer, label the experts, and solve for the router rows
\STATE Order the layers from the steps of their boundaries at finite $\lambda$
\FOR{each layer and each face $(e,e{+}1)$ of a cycle through its experts}
\STATE Measure jump Hessians in a window $\Tw\perp\mathcal P$ and find their rank-one matrices
\STATE Recover scales, the remaining row components and the output columns
\STATE Refine all parameters of the face on jumps at many points of the face
\ENDFOR
\STATE Merge the two faces of every expert, which also assigns each neuron to its expert
\STATE Recover attention from sequences of several positions, and assign heads to layers
\end{algorithmic}
\end{algorithm}

The steps rely on seven conditions (M1) to (M7) on the target, stated in Appendix~\ref{app:assumptions}.
Six of them, (M1) to (M3) and (M5) to (M7), are rank, separation and uniqueness conditions
on the readout, the routers, the experts and the attention layers.
We expect them to hold for parameters and base points in general position,
under the dimension conditions they state,
and a failure of any of them shows in a rank, a count or a residual computed from queries.
The seventh, (M4), asks that the second derivatives of a jump
contain no rank-one matrix other than those of its neurons.
We do not have a proof of (M4).
Section~\ref{sec:separate} gives a dimension count that shows when (M4) must fail,
our window keeps the dimension of that space far below the bound,
and in our experiment every neuron found on one face of an expert is also found on the other.

\section{Readout, Routing Jumps and the Router}
\label{sec:jump}

\subsection{Readout and Jumps}

This section makes the overview precise for a single position, $N=1$.
The attention layer is then the linear map $\bm U^{(\ell)}=\sum_h\bm U_h^{(\ell)}$,
because the softmax has one key.
Several positions are treated in Section~\ref{sec:attn}.

\begin{proposition}[Flattening]
\label{prop:flat}
Let $N=1$, $\|\bm u\|^2=d$, and let $\bm u$ lie on no routing boundary.
As $\lambda\to\infty$,
\begin{equation}
  F(\lambda\bm u)=\bm F_0(\bm u)+\lambda^{-1}\bm F_1(\bm u)+\lambda^{-2}\bm F_2(\bm u)+O(\lambda^{-3}),
\end{equation}
where $\bm F_0=\Wbar_U\bm u$ and
\begin{equation}
  \bm F_1=\Wbar_U\Proj\sum_{\ell=1}^{L}\Bigl[\bm U^{(\ell)}\bm u+\MoE^{(\ell)}(\bm u)\Bigr].
  \label{eq:F1}
\end{equation}
In $\bm F_2$, each sublayer enters through its Jacobian applied to the outputs of earlier sublayers,
together with the second-order term of the final RMSNorm.
The expansion is uniform on compact sets that stay away from all routing boundaries.
\end{proposition}

To see why the model flattens, follow one sublayer.
Its input is the residual stream $\lambda\bm u+\bm r$,
where $\bm r$ is the sum of the outputs of the earlier sublayers.
These outputs are computed from normalized inputs, so $\bm r$ stays bounded as $\lambda$ grows.
RMSNorm divides by the root mean square of $\lambda\bm u+\bm r$, which is about $\lambda$,
so the sublayer reads $\bm u$ plus a correction of size $1/\lambda$.
Its output is therefore its value at $\bm u$ plus $O(1/\lambda)$.
After $L$ layers the residual stream is $\lambda\bm u$ plus the sum
of all sublayer outputs at $\bm u$, plus $O(1/\lambda)$.
The final RMSNorm divides by about $\lambda$ once more
and returns $\bm u$ plus $1/\lambda$ times that sum.
The readout turns these two terms into $\bm F_0$ and $\bm F_1$.
The projection $\Proj$ appears because adding a multiple
of $\bm u$ to $\lambda\bm u$ only changes the scale,
which the normalization removes.
So $\bm F_1$ sees every sublayer output except its component along $\bm u$.

All layers read $\bm u$ because adding a bounded vector to $\lambda\bm u$
changes its normalized value by $O(1/\lambda)$ only~\cite{tang2026gpt2,konda2026identifiability}.
Precisely, write $\bm h=\lambda\bm u+\bm r$ with $\|\bm u\|^2=d$ and $\bm r$ bounded. Then
\begin{equation}
  \mathrm{RMS}_{\bm g}(\bm h)=\bm g\odot\Bigl[\bm u+\tfrac1\lambda\Proj\bm r\Bigr]+O(\lambda^{-2}).
  \label{eq:rmslead}
\end{equation}
The $O(\lambda^{-2})$ term is
\begin{equation*}
  \lambda^{-2}\,\bm g\odot\Bigl[-\tfrac{\bm u^\top\bm r}{d}\Proj\bm r-\tfrac{1}{2d}\|\Proj\bm r\|^2\bm u-\tfrac\epsilon2\bm u\Bigr].
\end{equation*}
The coefficients are smooth functions of $\bm u$ inside each routing region of the sphere.
Across a boundary, $\bm F_1$ jumps and $\bm F_0$ does not.

\begin{proof}[of Proposition~\ref{prop:flat}]
Write $\bm r^{(\ell)}=\bm h^{(\ell)}-\lambda\bm u$.
At one position, attention in layer $1$ receives $\bm g^{(1)}_1\odot\bm u+O(\lambda^{-1})$.
The softmax has a single key, so it returns $\bm U^{(1)}\bm u+O(\lambda^{-1})$,
with the gain folded into $\bm U^{(1)}$.
By~\eqref{eq:rmslead}, the MoE of layer $1$ receives $\bm g^{(1)}_2\odot\bm u+O(\lambda^{-1})$.
Since $\bm u$ keeps a positive distance $\mu$ from every boundary,
the selected set is the same for every input within $O(1/\lambda)$ of $\bm u$ once $\lambda>C/\mu$,
and the MoE is smooth there.
It therefore returns $\MoE^{(1)}(\bm u)+O(\lambda^{-1})$ in canonical parameters.
By induction over the sublayers,
\begin{equation}
  \bm r^{(\ell)}=\sum_{\ell'\le\ell}\bigl[\bm U^{(\ell')}\bm u+\MoE^{(\ell')}(\bm u)\bigr]+O(1/\lambda).
  \label{eq:rell}
\end{equation}
Applying~\eqref{eq:rmslead} to the final RMSNorm gives $\bm F_0=\Wbar_U\bm u$ and~\eqref{eq:F1}.
At the next order, the input of a sublayer of layer $\ell$ deviates from $\bm u$
by $\Proj\bm r/\lambda$,
where $\bm r$ collects the outputs of the sublayers before it.
So in $\bm F_2$ each sublayer enters through its Jacobian applied to the outputs
of earlier sublayers only.
Every sublayer is analytic in its input where its selected set is fixed,
so the expansion continues with an $O(\lambda^{-3})$ remainder and uniform constants.
\qed
\end{proof}

The term $\bm F_0$ is linear in $\bm u$ and contains no constant, since the model has no biases.
For $\bm u=\sqrt d\,\bm e_i$ the combination $2F(2\lambda\bm u)-F(\lambda\bm u)$ cancels the $1/\lambda$ term,
\begin{equation}
  2F(2\lambda\bm u)-F(\lambda\bm u)=\bm F_0(\bm u)+O(\lambda^{-2}),
  \label{eq:readout}
\end{equation}
so $2d$ queries give every column of $\Wbar_U$.
We assume (M1).
Then $\Wbar{}_U^{+}\bm F_1$ is the sum in~\eqref{eq:F1} after the projection,
and we observe the model in these residual coordinates from now on.
Later steps read only a fixed random subset of the logit coordinates,
and apply the pseudo-inverse of the corresponding rows of $\Wbar_U$.

Once $\bm F_0$ is known, $\lambda\bigl(F(\lambda\bm u)-\bm F_0(\bm u)\bigr)=\bm F_1+\bm F_2/\lambda+\bm F_3/\lambda^2+\cdots$.
Write $\bm G(\lambda)$ for the left-hand side.
The Richardson combination
\begin{equation}
  \tfrac13\bm G(\lambda)-2\bm G(2\lambda)+\tfrac83\bm G(4\lambda)=\bm F_1(\bm u)+O(\lambda^{-3})
  \label{eq:rich}
\end{equation}
removes the next two terms with three queries.
A cheaper version with two queries, $2\bm G(2\lambda)-\bm G(\lambda)$, removes one term.
Section~\ref{sec:float} discusses the choice of $\lambda$.

The routing boundary of layer $\ell$ between experts $a$ and $b$ is the set of inputs
where $a$ and $b$ hold ranks $k$ and $k+1$ with equal scores.
At large input scale it lies in the hyperplane with normal $\wbar{}^{(\ell)}_a-\wbar{}^{(\ell)}_b$.
Two experts that hold ranks $1$ and $2$ can also tie,
but this changes no selected set and produces no jump.

\begin{lemma}[Jump]
\label{lem:jump}
Let $N=1$, and let $\bm u$ lie on the routing boundary of layer $\ell$ between $a$
and $b$ and on no other boundary.
Let $\bm n$ be its normal, with $a$ selected on the side of $+\bm n$,
and let $w$ be the routing weight that $a$ and $b$ share at $\bm u$.
Then
\begin{multline}
  \Delta\bm F_1(\bm u)=\lim_{\delta\downarrow0}\bigl[\bm F_1(\bm u+\delta\bm n)-\bm F_1(\bm u-\delta\bm n)\bigr]\\
  =\Wbar_U\Proj\,w\,\bigl(E^{(\ell)}_a-E^{(\ell)}_b\bigr)(\bm u),
  \label{eq:jump}
\end{multline}
where $\bm F_1$ is extended off the sphere by $\bm F_1(c\bm u)=c^{-1}\bm F_1(\bm u)$.
\end{lemma}

\begin{proof}
Every term of~\eqref{eq:F1} other than $\MoE^{(\ell)}$ is continuous at $\bm u$,
since $\Wbar_U$, the projection and each $\bm U^{(\ell')}\bm u$ are continuous,
and each other MoE keeps its selected set near $\bm u$.
Let $C$ be the $k-1$ experts selected on both sides.
On the side of $+\bm n$ the selected set is $C\cup\{a\}$, and on the other side $C\cup\{b\}$.
The normalizers $\sum_{c\in C}e^{s_c}+e^{s_a}$
and $\sum_{c\in C}e^{s_c}+e^{s_b}$ have the same limit, because $s_a=s_b$ at $\bm u$.
So the weights of $C$ are continuous, and the weights of $a$ and $b$ have the common limit $w$.
Hence the limit of $\MoE^{(\ell)}(\bm u+\delta\bm n)-\MoE^{(\ell)}(\bm u-\delta\bm n)$
is $w\,(E_a-E_b)(\bm u)$,
and multiplying by $\Wbar_U\Proj$ gives~\eqref{eq:jump}.
If $a$ and $b$ are selected on both sides, the selected set does not change and the limit is zero.
\qed
\end{proof}

For a single MoE network without normalization, Zhang et al.\ derive the same jump,
in which the weights of the retained experts cancel~\cite{zhang2026moe}.
Lemma~\ref{lem:jump} shows that it survives inside a residual Transformer,
where all other layers cancel at first order.
For example, take a layer with $E=3$ experts and $k=2$,
at a point where expert $1$ has the largest score.
On one side of the boundary between experts $2$
and $3$ the layer selects $\{1,2\}$ and outputs $w_1E_1+w_2E_2$.
On the other side it selects $\{1,3\}$ and outputs $w'_1E_1+w_3E_3$.
On the boundary the scores of $2$ and $3$ are equal,
so the two softmax normalizers agree, $w_1=w'_1$ and $w_2=w_3=w$.
The difference of the outputs is $w(E_2-E_3)$.
Expert $1$ cancels, and so does every other layer, whose selected set does not change at this point.

In the language of differential cryptanalysis,
two inputs on either side of a boundary have a single active component.
All smooth parts differ by $O(\delta)$, and only the swapped experts differ by $O(1)$.
Lemma~\ref{lem:jump} uses the fact that the same scores select the experts and weight them.
Routers that add a bias to the selection scores only~\cite{wang2024auxiliary,deepseekai2024v3}
break the equality $w_a=w_b$ and are not covered.

The weight $w$ depends on the scores of the experts that stay selected.
For top-2 routing it is $w=1/(1+e^{s_c-s_a})$, where $c$ is the top expert.
On a boundary, $w$ is therefore a known function of the normalized router rows
and the unknown factor $\kappa_\ell$ of Section~\ref{sec:router}.
The jump is a function of $\bm u$ on the hyperplane,
and nothing outside the two experts, the readout and the router of layer $\ell$ enters it.
Two remarks limit this statement.
It holds for the coefficient $\bm F_1$ only, and the next coefficient $\bm F_2$ mixes layers.
The jump also carries the projection $\Proj$,
which removes the radial component of $E_a-E_b$ at every point.

\subsection{Recovering the Router}
\label{sec:router}

The positions of the jumps determine the router.
The attack finds them in five steps, and only the first two make queries.
The first step walks along random great circles
of the sphere $\|\bm u\|^2=d$ at a fixed large $\lambda$,
reading the logits at equally spaced angles.
A jump of $\bm F_1$ between two neighboring points shows as a pair
of large second differences of opposite sign,
while the smooth parts give second differences of the order of the squared angle step.
Bisection on the angle then locates the crossing.
At finite $\lambda$ the boundary is displaced by $O(1/\lambda)$, as Lemma~\ref{lem:order} shows.
We therefore locate each crossing at two larger values of $\lambda$
and extrapolate its position linearly in $1/\lambda$ to the limit.

The second step fits the normals. Near a located point the boundary
is a piece of a hyperplane through the origin.
Further points of it are found
by bisection along short paths that cross the boundary near the first point.
We collect $16$ more points than the $d-1$ that a hyperplane through the origin needs,
and fit the normal by a singular value decomposition.
The ratio of the two smallest singular values measures how well the points lie on one hyperplane.
A point set that strays across a second boundary gives a large ratio, and such fits are rejected.
Crossings whose normals agree up to sign are merged.
At each accepted boundary we also measure the jump at a few points,
and keep only boundaries where the jump is clearly nonzero.
This confirms that each accepted boundary changes a selected set.

The third step groups the boundaries by layer. The normals of layer $\ell$ lie in the subspace
$\mathcal P_\ell=\operatorname{span}\{\wbar{}^{(\ell)}_i-\wbar{}^{(\ell)}_j\}$ of dimension $E-1$.
Under (M2) these subspaces are linearly independent, which needs $L(E-1)\le d$.
Every normal of layer $\ell$ is
then an exact linear combination of $E-1$ other normals of the same layer,
and of no set of normals from other layers.
We group the normals by this property,
finding the combinations by orthogonal matching pursuit,
and check that every group spans a space of dimension exactly $E-1$.
The groups are the layers, still without their order.

The fourth step labels the experts. Within one layer, every boundary corresponds to a pair of experts.
Three boundaries $(a,b)$, $(b,c)$ and $(c,a)$ have linearly dependent normals,
because $(\wbar_a-\wbar_b)+(\wbar_b-\wbar_c)+(\wbar_c-\wbar_a)=\bm 0$.
Under (M2), no other triple of boundaries of the layer is dependent.
We call the dependent triples triangles.
Two boundaries share an expert exactly when they lie in a common triangle.
The boundaries that share an expert with $(a,b)$ split into two classes,
those that contain $a$ and those that contain $b$,
and two members of different classes form a triangle
with $(a,b)$ only if they are $(a,c)$ and $(b,c)$.
Joining these classes across all boundaries of the layer yields $E$ classes, one per expert,
and labels every boundary with its pair.
This is the recovery of a complete graph from its line graph.
A layer whose experts appear in all $\binom E2$ pairs has $\binom E3$ triangles.
For example, with $E=4$ a layer has six boundaries, from $(1,2)$ to $(3,4)$, and four triangles.
The boundary $(1,2)$ shares a triangle with $(1,3)$ and $(2,3)$, and another with $(1,4)$ and $(2,4)$,
so these four are its neighbors.
The neighbors $(1,3)$ and $(2,3)$ close a triangle with $(1,2)$,
so they contain different experts of $(1,2)$.
The neighbors $(1,3)$ and $(1,4)$ share an expert, through the triangle with $(3,4)$,
but do not close a triangle with $(1,2)$, so they contain the same expert of $(1,2)$.
This splits the neighbors into $\{(1,3),(1,4)\}$ and $\{(2,3),(2,4)\}$,
the classes of experts $1$ and $2$.
The names of the experts are arbitrary,
which is the relabeling symmetry of Section~\ref{sec:canonical}.

The fifth step solves for the router rows. Within a layer,
each labeled boundary $f=(a,b)$ with unit normal $\bm n_f$ gives
\begin{equation}
  \wbar_a-\wbar_b=c_f\,\bm n_f
  \label{eq:rowsys}
\end{equation}
for an unknown scalar $c_f$.
We set the row of one expert to zero, which removes the common row,
and solve the homogeneous linear system~\eqref{eq:rowsys}
for the remaining $E-1$ rows and all $c_f$.
Each boundary gives only the direction of a difference of two rows, not its length.
Around a triangle the three differences sum to zero,
and three pairwise non-parallel vectors that are linearly dependent
sum to zero only with one set of lengths up to a common factor.
So each triangle fixes the ratios of its three $c_f$.
When all pairs of experts are labeled, the triangles link all $c_f$,
and the solution space has dimension one.
This gives the rows $\bm R^{(\ell)}$ up to one nonzero factor,
\begin{equation}
  \Wbar{}_g^{(\ell)}=\kappa_\ell\bm R^{(\ell)}+\bm 1\bm c^\top,
\end{equation}
where we normalize $\bm R^{(\ell)}$ to unit mean row norm.
The construction of the router rows from the normals follows Zhang et al.~\cite{zhang2026moe}.

The linear system does not fix the sign of $\kappa_\ell$.
At a located point of boundary $(a,b)$, exactly $k-1$ experts score above $a$ and $b$.
Under $\bm R^{(\ell)}\mapsto-\bm R^{(\ell)}$ the order of the scores reverses,
and $E-k-1$ experts score above the pair.
These two counts differ when $E\neq2k$, so a vote over the located points fixes the sign.
When $E=2k$ the two counts are equal, and both signs give the same set of boundaries.
The routing weights still differ, because the two signs select complementary sets of experts.
We then fit the scales of Section~\ref{sec:rest} on one face under each sign
and keep the sign with the smaller residual.
After fixing the sign, $\kappa_\ell>0$.

The factor $\kappa_\ell$ does not change which experts are selected, but it changes their weights.
Zhang et al.\ recover this factor
by a one-dimensional search inside a routing region~\cite{zhang2026moe}.
It is fitted on each face together with the experts in Section~\ref{sec:rest},
and fixed for the layer in Section~\ref{sec:merge}.

The recovered routers also tell, for any input, which experts every layer selects at large scale.
Later steps use this to keep their queries inside known routing regions.

\subsection{Ordering the Layers}
\label{sec:order}

The leading term $\bm F_1$ is symmetric in the layers, so the order comes from the next term.
The MoE of layer $\ell$ reads $\lambda\bm u$ plus the outputs $\bm r_{<\ell}(\bm u)$
of earlier sublayers,
and these outputs shift its boundaries slightly.

At finite $\lambda$, the router of layer $\ell$ reads the normalized residual stream,
which is $\bm u+\Proj\bm r_{<\ell}/\lambda$ to first order.
Its boundary between $a$ and $b$ is where the score difference
$\bm c^\top(\bm u+\Proj\bm r_{<\ell}/\lambda)$ vanishes.
It therefore lies not on the hyperplane $\bm c^\top\bm u=0$,
but at a distance of about $-\bm c^\top\bm r_{<\ell}/(\lambda\|\bm c\|)$ from it.
This offset depends on the outputs of the earlier sublayers at $\bm u$.
When $\bm u$ crosses a boundary of an earlier layer,
that layer switches experts, $\bm r_{<\ell}$ jumps, and the offset jumps with it.
An earlier boundary never sees a later layer, so it moves smoothly across later boundaries.

\begin{lemma}[Causal steps]
\label{lem:order}
Let $N=1$.
At finite $\lambda$, the boundary of layer $\ell$ between $a$
and $b$ is displaced along its unit normal by
\begin{equation}
  \Delta_\perp=-\frac{\bm c^\top\bm r_{<\ell}(\bm u)}{\lambda\|\bm c\|}+O(\lambda^{-2}),\qquad \bm c=\wbar{}^{(\ell)}_a-\wbar{}^{(\ell)}_b .
  \label{eq:disp}
\end{equation}
Where it crosses a boundary of an earlier layer $\ell'<\ell$,
the vector $\bm r_{<\ell}$ jumps, so $\Delta_\perp$ makes a step, which is generically nonzero.
A boundary of layer $\ell'$ makes no step where it crosses a boundary of a later layer.
\end{lemma}

The rule is therefore simple.
Take two boundaries of different layers that cross,
and check which of the two makes a step.
The boundary with the step belongs to the later layer.
The lemma is an analogue of the bending of deeper ReLU boundaries
where they meet boundaries of earlier neurons~\cite{rolnick2020reverse}.

\begin{proof}
At finite $\lambda$, the MoE of layer $\ell$ reads $\mathrm{RMS}(\lambda\bm u+\bm r_{<\ell})$,
which by~\eqref{eq:rmslead} has direction $\bm u+\Proj\bm r_{<\ell}/\lambda+O(\lambda^{-2})$.
Its score difference between $a$ and $b$ is
$\bm c^\top\bm u+\bm c^\top\Proj\bm r_{<\ell}/\lambda+O(\lambda^{-2})$.
Moving $\bm u$ on the sphere
by $t$ along $\bm c/\|\bm c\|$ changes $\bm c^\top\bm u$ by $t\|\bm c\|$,
and the projection does not change the component of $\bm r_{<\ell}$ along $\bm c$ to first order,
because $\bm c^\top\bm u=0$ on the limiting boundary.
Setting the score difference to zero gives~\eqref{eq:disp}.
The vector $\bm r_{<\ell}$ contains the MoE of every layer $\ell'<\ell$.
Where the boundary crosses a boundary of layer $\ell'$,
the argument of Lemma~\ref{lem:jump}, applied to the residual stream,
shows that $\bm r_{<\ell}$ differs between the two sides by $w'(E'_{a'}-E'_{b'})$.
So $\Delta_\perp$ steps by $-\bm c^\top w'(E'_{a'}-E'_{b'})/(\lambda\|\bm c\|)$,
which is nonzero unless this vector is orthogonal to $\bm c$.
Conversely, the input of layer $\ell'$ depends only on earlier sublayers,
at every order in $1/\lambda$,
so no boundary of a later layer enters the position of a boundary of layer $\ell'$.
\qed
\end{proof}

The test works as follows. For two layers $A$ and $B$,
pick a boundary of each and a point $\bm x$ on both,
far from all other boundaries according to the recovered routers.
The recovered routers tell where the two boundary pieces meet, and we search for such points there.
Move from $\bm x$ along the boundary of $A$, across the boundary of $B$,
to points at signed distances $\pm t$ and $\pm2t$ from the boundary of $B$.
At each of the four points, find by bisection the position of the boundary of $A$ along its normal,
at a fixed finite $\lambda$.
If $A$ is the later layer,
this position is a smooth function on each side with a step between the sides.
If $A$ is the earlier layer, the position is smooth across.
Comparing the positions on the two sides exposes the step,
and the same test with the roles of $A$ and $B$ exchanged gives the reverse comparison.
We repeat the test at several crossings for each pair of layers and take the majority.

One comparison for each pair of layers gives a tournament on the layers.
By Lemma~\ref{lem:order} it is transitive,
and its unique topological order is the order of the layers.
A cycle in the tournament would show that a comparison failed,
so transitivity is a check that uses queries only.
The test needs only the routers, so the order is known before any expert is recovered.

Under (M2), every comparison has a definite answer, and the order is exact.
The step is of order $1/\lambda$, like the displacement itself,
and Section~\ref{sec:eval-router} reports the measured steps.

\section{Recovering the Experts}
\label{sec:experts}

Each jump is the output of a SwiGLU network with $2m$ neurons, the difference of two experts.
We call a \emph{face} a boundary on which the attack recovers neurons.
In each layer we use the $E$ faces $(e,e{+}1 \bmod E)$,
which form a cycle, so that every expert lies on exactly two faces.
We write a neuron as $f_n(\bm z)=\bm v_n\,\mathrm{SiLU}(\bm a_n^\top\bm z)\,\bm b_n^\top\bm z$,
where $\bm a_n$ and $\bm b_n$ are its rows of $\Wbar_1$ and $\Wbar_3$,
and $\bm v_n$ is its column of $\bm W_2$.
On a face $(a,b)$, the jump is $w\sum_n\epsilon_n f_n$
with $\epsilon_n=+1$ for the neurons of $a$ and $-1$ for those of $b$.
The sign $\epsilon_n$ can be absorbed into $\bm v_n$,
so a single face does not tell which of its neurons belong to which expert.
Section~\ref{sec:merge} resolves this.

The steps of this section produce, for every neuron of a face,
the direction of $\bm a_n$ on a window, then its scale and its components outside the window,
then the component of $\bm b_n$ along $\bm a_n$ and the rest of $\bm b_n$, and finally $\bm v_n$.
Every step uses queries on the face only.

\subsection{Staying on a Face}
\label{sec:window}
To differentiate a jump, the queries around a base point must stay on the same face
and must not cross any other boundary.
The jump~\eqref{eq:jump} also carries the projection
and the weight $w$, which both vary with $\bm u$.
We handle all of this with one choice of directions.

Let $\mathcal P=\mathcal P_1+\cdots+\mathcal P_L$ be the span
of the router-row differences of all layers,
known from Section~\ref{sec:router}.
We fix a \emph{window} $\Tw$, a $q$-dimensional subspace of $\mathcal P^\perp$, shared by all faces.
Base points $\bm p$ lie on the face, in $\Tw^\perp$, with $\|\bm p\|^2=d$.
They are drawn at random under three conditions, all checked with the recovered routers.
The pair $(a,b)$ holds ranks $k$ and $k+1$ at $\bm p$,
$\bm p$ keeps a minimum angle to every other boundary,
and the base points of a face are spread over the face.
A query moves to $\bm u(\bm t)=\sqrt d\,(\bm p+\bm t)/\|\bm p+\bm t\|$ with $\bm t\in\Tw$.
Since $\Tw\perp\mathcal P$, every score difference of every layer
is only multiplied by a common positive factor.
No selected set changes, the point stays on the face,
and the routing weights depend on $\bm t$ only through $\|\bm t\|^2$.
The logits are then read along directions $\bm r\in\mathcal R_{\bm p}=\Tw^\perp\ominus\operatorname{span}(\bm p)$,
which has dimension $d-q-1$.
These are orthogonal to every $\bm u(\bm t)$, so the projection does not affect them.
For each $\bm t$, the jump at $\bm u(\bm t)$ is read from side points along the normal of the face,
as described in Section~\ref{sec:float}.

\begin{lemma}[Window Hessian]
\label{lem:window}
Under these conditions, for every $\bm r\in\mathcal R_{\bm p}$,
the function $\phi_{\bm r}(\bm t)=\bm r^\top\Wbar{}_U^{+}\Delta\bm F_1(\bm u(\bm t))$
has at $\bm t=0$ the Hessian
\begin{equation}
  \nabla^2\phi_{\bm r}=w\sum_n\epsilon_n(\bm r^\top\bm v_n)\,\bm Q_n+c_{\bm r}(\bm p)\,\bm I_{\Tw},
  \label{eq:hess}
\end{equation}
where
\begin{equation*}
  \bm Q_n=\gamma_n\,\bm a_n^{\Tw}\bm a_n^{\Tw\top}+\beta'_n\bigl(\bm a_n^{\Tw}\bm b_n^{\Tw\top}+\bm b_n^{\Tw}\bm a_n^{\Tw\top}\bigr).
\end{equation*}
The matrix $\bm Q_n$ depends on $\bm p$.
Here $\bm a^{\Tw}$ is the component of $\bm a$ in $\Tw$,
the sum runs over the neurons of $a$ and $b$,
$\gamma_n=\mathrm{SiLU}''(\bm a_n^\top\bm p)\,\bm b_n^\top\bm p$,
$\beta'_n=\mathrm{SiLU}'(\bm a_n^\top\bm p)$,
and $c_{\bm r}(\bm p)$ is a scalar.
\end{lemma}

The identity term comes from the normalization of the queries and from the routing weights.

\begin{proof}
Let $c(\bm t)=(1+\|\bm t\|^2/d)^{-1/2}$, so that $\bm u(\bm t)=c(\bm t)(\bm p+\bm t)$,
because $\|\bm p+\bm t\|^2=d+\|\bm t\|^2$.
For router rows $i,j$ of any layer, $\wbar_i-\wbar_j\in\mathcal P\perp\Tw$,
so $(\wbar_i-\wbar_j)^\top\bm u(\bm t)=c(\bm t)(\wbar_i-\wbar_j)^\top\bm p$.
Every layer keeps the order of its scores,
and by Lemma~\ref{lem:jump} the jump at $\bm u(\bm t)$
is $\Wbar_U\Proj\,\omega(c(\bm t))\,J(\bm u(\bm t))$,
where $J=E_a-E_b$ and $\omega(c)$ is the common weight of $a$
and $b$ when all score differences of layer $\ell$ are multiplied by $c$,
with $\omega(1)=w$.
Since $\Wbar{}_U^{+}\Wbar_U=\bm I$ and $\bm r^\top\bm u(\bm t)=0$ for $\bm r\in\mathcal R_{\bm p}$,
we get $\phi_{\bm r}(\bm t)=\omega(c(\bm t))\,g_{\bm r}(\bm u(\bm t))$
with $g_{\bm r}=\bm r^\top J$.
From $c(\bm t)=1-\|\bm t\|^2/(2d)+O(\|\bm t\|^4)$,
the function $\omega(c(\bm t))$ has zero gradient
and Hessian $-(\omega'(1)/d)\,\bm I_{\Tw}$ at $\bm t=0$,
and $\bm u(\bm t)=\bm p+\bm t-\tfrac{\|\bm t\|^2}{2d}\bm p+O(\|\bm t\|^3)$.
Hence the Hessian of $g_{\bm r}(\bm u(\bm t))$ at $0$
is the restriction of $\nabla^2g_{\bm r}(\bm p)$ to $\Tw$
minus $(\bm p^\top\nabla g_{\bm r}(\bm p)/d)\,\bm I_{\Tw}$.
The product rule shows that $\nabla^2\phi_{\bm r}(0)$
is $w$ times that restriction plus $c_{\bm r}\bm I_{\Tw}$,
with $c_{\bm r}=-\bigl(w\,\bm p^\top\nabla g_{\bm r}(\bm p)+\omega'(1)\,g_{\bm r}(\bm p)\bigr)/d$.
Finally, the Hessian of $\mathrm{SiLU}(\bm a^\top\bm z)\,\bm b^\top\bm z$ is
$\mathrm{SiLU}''(\bm a^\top\bm z)(\bm b^\top\bm z)\,\bm a\bm a^\top+\mathrm{SiLU}'(\bm a^\top\bm z)(\bm a\bm b^\top+\bm b\bm a^\top)$,
which gives~\eqref{eq:hess}.
\qed
\end{proof}

Two features of the lemma matter for what follows.
The Hessian does not depend on the components of the rows outside $\Tw$,
except through the scalars $\gamma_n$, $\beta'_n$ and $c_{\bm r}$, which depend on the base point.
And the matrices $\bm a\bm a^\top$
and $\bm a\bm b^\top+\bm b\bm a^\top$ do not depend on $\bm r$ or $\bm p$.

To see why rank-one matrices appear,
consider first a GELU neuron of a dense model,
$\bm v\,\mathrm{GELU}(\bm a^\top\bm z)$.
Its Hessian along any readout direction $\bm r$ is
\[
  (\bm r^\top\bm v)\,\mathrm{GELU}''(\bm a^\top\bm z)\,\bm a\bm a^\top.
\]
At every base point and for every readout direction it
is a multiple of the same rank-one matrix $\bm a\bm a^\top$.
For a sum of neurons, every measured Hessian is a combination of these rank-one matrices,
with coefficients that change from one base point to the next.
Many measured Hessians therefore span the space of the rank-one matrices of the neurons,
and inside this span the rank-one matrices are the neurons,
unless the span is so large that it contains other rank-one matrices by accident.
A SwiGLU neuron adds the term $\bm a\bm b^\top+\bm b\bm a^\top$.
This matrix has rank two and is indefinite, so it is never of rank one,
and its coefficient $\beta'_n$ varies independently of $\gamma_n$.
Each SwiGLU neuron thus contributes two matrices to the span,
of which only $\bm a\bm a^\top$ has rank one.
The window is orthogonal to every router so that no query in it leaves the face,
and the readout directions are orthogonal to the window and to $\bm p$
so that the normalization does not mix the window into what we read.

\subsection{Separating the Neurons}
\label{sec:separate}
By~\eqref{eq:hess}, the Hessians of all base points
and readout directions lie in one linear space $\mathcal H$.
It is spanned by the matrices $\bm a^{\Tw}_n\bm a^{\Tw\top}_n$,
the matrices $\bm a^{\Tw}_n\bm b^{\Tw\top}_n+\bm b^{\Tw}_n\bm a^{\Tw\top}_n$ and $\bm I_{\Tw}$,
so its dimension $D$ is at most $2\cdot 2m+1$.
We assume (M3), that the measured Hessians span $\mathcal H$.
This needs at least $D$ measured matrices,
and it needs that the coefficients $\gamma_n$ and $\beta'_n$ vary independently across base points.
They do so generically, since they depend on $\bm a_n^\top\bm p$ and $\bm b_n^\top\bm p$.
In particular, the matrix $\bm a^{\Tw}_n\bm a^{\Tw\top}_n$ then lies in $\mathcal H$ on its own.
Finding the neurons thus means finding the rank-one matrices in $\mathcal H$.
This is the window method of Tang and Wang for GELU neurons~\cite{tang2026gpt2},
with two changes.
The window is orthogonal to every router,
and a SwiGLU neuron contributes a second, mixed matrix next to its rank-one matrix.

A counting argument says when the rank-one matrices can be isolated.
\begin{proposition}[Counting]
\label{prop:count}
Let $\mathcal H$ be a linear space of symmetric $q\times q$ matrices of dimension $D\ge q(q-1)/2+2$.
Then $\mathcal H\otimes\mathbb C$
contains infinitely many pairwise non-proportional matrices of rank one.
\end{proposition}

\begin{proof}
In the projective space of symmetric $q\times q$ complex matrices, of dimension $q(q+1)/2-1$,
the matrices of rank one form the Veronese variety of dimension $q-1$,
and $\mathcal H\otimes\mathbb C$ is a linear subspace of dimension $D-1$.
By the projective dimension theorem, every component of their intersection has dimension at least
$(D-1)+(q-1)-(q(q+1)/2-1)=D-q(q-1)/2-1\ge1$,
so the intersection is infinite.
\qed
\end{proof}

Over the reals the intersection can be smaller,
so Proposition~\ref{prop:count} is a counting guide, not a proof that a real search fails.

So the window has to be large enough that $D$ stays below this bound.
For the window size $q=128$ that we use, the bound is $q(q-1)/2+2=8{,}130$.
One jump of tiny-mixtral-30m has $D=2\cdot1{,}024+1=2{,}049$, well below it.
The $L\cdot k\cdot m=4{,}096$ neurons that are active together in one routing region
would give $D=8{,}193$, above it.
At this window size, the rank-one matrices of a whole routing region are not expected to be isolated,
while those of one jump can.
Below this bound we assume (M4),
that $\mathcal H$ contains no rank-one matrix besides those of the neurons,
which we do not prove (Appendix~\ref{app:assumptions}).

The search proceeds as follows.
At every base point we measure the Hessian of the jump along $\Tw$
for each readout direction by central differences.
The stencil uses the base point, the points $\pm h\bm e_i$ and the points $\pm h(\bm e_i+\bm e_j)$,
which gives all $q(q+1)/2$ entries from $q^2+q+1$ points.
The same stencil is repeated with step $2h$, and the two are combined to cancel the $O(h^2)$ term.
We write each symmetric matrix as a vector of its upper triangle
and take the singular value decomposition of all measured matrices.
The dimension of $\mathcal H$ is placed at the largest ratio of consecutive singular values
in a range that contains $2\cdot2m+1$, and it should equal $2\cdot2m+1$.

To find the rank-one matrices, we draw random elements of the part of $\mathcal H$
not yet explained by the solutions found so far,
take the leading eigenvector of each as a start,
and refine it by Gauss--Newton on
$\min_{\|\bm x\|=1}\|\bm x\bm x^\top-P_{\mathcal H}(\bm x\bm x^\top)\|_F$.
New solutions with a small residual are kept, and repeats of an earlier one up to sign are dropped,
until $2m$ are found.
Each solution is the direction of an input row $\bm a_n^{\Tw}$, up to sign.
For each solution $\bm x$, the vectors $\bm y$ with $\bm x\bm y^\top+\bm y\bm x^\top\in\mathcal H$
form a linear space, found from a small singular value decomposition.
For a single neuron it is the plane spanned by $\bm a_n^{\Tw}$ and $\bm b_n^{\Tw}$.
Two neurons whose input rows are almost parallel on $\Tw$ can return as one solution.
The space of $\bm y$ then has dimension three, and both neurons are kept.
If fewer than $2m$ solutions pass the residual test,
the search continues in the part of $\mathcal H$ still unexplained, with a looser threshold,
and if more than $2m$ pass, the solutions with the worst fit are dropped.
Finally all measured Hessians are fitted jointly by the decomposition~\eqref{eq:hess},
which refines, for every neuron, the solution $\bm x_n$ and a second vector $\bm y_n$ of its plane,
and gives, at every base point,
the coefficients of $\bm x_n\bm x_n^\top$ and of $\bm x_n\bm y_n^\top+\bm y_n\bm x_n^\top$.
Tang and Wang use the subspace power method~\cite{kileel2019spm} for the corresponding task.
Our search differs in that it deflates the solutions already found
and checks every candidate against the full space $\mathcal H$.

\subsection{Scales, Output Columns and the Rest of the Rows}
\label{sec:rest}
The search gives directions on $\Tw$ only.
We write $\bm a_n=s_n\hat{\bm a}_n$ with an unknown scale $s_n$,
and $\bm b_n=\mu_n\bm a_n+\tilde{\bm b}_n$,
where $\tilde{\bm b}_n$ is the part found from the plane.
Three groups of unknowns remain.
They are the components of $\hat{\bm a}_n$ and $\tilde{\bm b}_n$ outside $\Tw$,
the scalars $s_n$ and $\mu_n$ together with the factor $\kappa$ of the face,
and the output columns $\bm v_n$.

For the components outside the window, we take mixed second derivatives of the jump at a base point,
one step along $\Tw$ and one step along a direction $\bm o$ outside $\Tw$.
The direction $\bm o$ ranges over the complement of $\Tw$ without $\bm p$
and the normal of the face.
This complement includes the part of $\mathcal P$ orthogonal to the normal.
For a neuron with known window direction, the mixed derivative is linear in
$\bm o^\top\hat{\bm a}_n$ and $\bm o^\top\tilde{\bm b}_n$,
with coefficients given by the Hessian coefficients of the previous step.
A step along $\bm o\in\mathcal P$ changes the routing weight,
which adds a term proportional to the first derivative of the jump along $\Tw$.
We measure that first derivative and include the term with an extra unknown factor.
Stacking all readout directions gives an overdetermined linear system for the outside components,
solved by least squares.
Assumption (M5) asks that it has a unique solution.
The component along the normal of the face is invisible on the face and stays unknown.

Next we fix the scales.
For each neuron, the joint refinement gives two coefficient profiles over the base points.
With $\alpha_{n,\bm p}=s_n\hat{\bm a}_n^\top\bm p$, they are proportional to
\begin{align}
  &w_{\bm p}\,\mathrm{SiLU}'(\alpha_{n,\bm p}),\\
  &w_{\bm p}\,s_n\Bigl[\mathrm{SiLU}''(\alpha_{n,\bm p})\,\tilde{\bm b}_n^\top\bm p
  +\mu_n\bigl(\mathrm{SiLU}''(\alpha_{n,\bm p})\,\alpha_{n,\bm p}+2\,\mathrm{SiLU}'(\alpha_{n,\bm p})\bigr)\Bigr],
\end{align}
with one common factor that contains $\bm v_n$.
Here $w_{\bm p}$ is the routing weight at $\bm p$,
a known function of the normalized router rows and $\kappa$.
For fixed $\kappa$ and $s_n$, the common factor and $\mu_n$ follow by linear least squares.
The SiLU is neither odd nor homogeneous,
so the profile over the base points fixes both the sign and the size of $s_n$.
This differs from ReLU networks.
A ReLU is positively homogeneous, so the scale of an input row can be moved to the output column,
and only the direction of the row is determined.
For SiLU, $\mathrm{SiLU}(sx)$ is not a multiple of $\mathrm{SiLU}(x)$,
and the shape of the profile as a function of $\hat{\bm a}_n^\top\bm p$ reveals $s$.
We find $s_n$ by a grid search followed by a bounded one-dimensional refinement.
The factor $\kappa$ is shared by all neurons of the face.
We choose it by minimizing the median fit cost over a subset of neurons,
first on a coarse grid and then on a fine one.

With $\bm a_n$, $\bm b_n$ and $\kappa$ known up to the normal components,
the jump at any point of the face is linear in the output columns.
We measure jumps at many random points of the face and solve for all $\bm v_n$ by least squares.
The projection $\Proj$ of~\eqref{eq:jump} is part of this linear model.
It removes a different radial direction at every point, so the columns are still determined.

The outside components from mixed derivatives are less accurate than the window directions,
because they rest on fewer measurements.
A second window repeats the search of Section~\ref{sec:separate}.
It consists of directions of $\mathcal P^\perp$ outside the first window,
together with a part of the first window, so that the two windows overlap.
The neurons of the two windows are matched by their coordinates on the shared directions,
which must agree up to sign and scale.
For tiny-mixtral-30m the two windows together cover all of $\mathcal P^\perp$.
The second window replaces the components on $\mathcal P^\perp$ outside the first window.
The components in $\mathcal P$, except the normal of the face,
keep their estimates from the mixed derivatives,
and the refinement of Section~\ref{sec:refine} improves them.

After these steps, every neuron of a face is known except
for the components of its rows along the normal of the face,
and the attribution of the neuron to one of the two experts.

\subsection{Refining and Merging the Faces}
\label{sec:refine}
\label{sec:merge}
The previous steps give a good starting point for a fit directly to the jumps.
On a large set of random points of the face, with a part held out,
we read the jump at each point from four side points and fit the model~\eqref{eq:jump}.
Points whose side points come close to another boundary are removed first,
using the recovered routers.
Points whose initial residual is far above the median are also removed,
since a crossing that the routers did not predict gives a large residual.

The unknowns of one face are the scales $s_n$ and $\mu_n$,
the components of $\hat{\bm a}_n$ and $\tilde{\bm b}_n$ in $\mathcal P$ orthogonal to the normal,
the output columns $\bm v_n$, and the factor $\kappa$ of the face.
The model includes the routing weight and the projection.
Two Gauss--Newton solvers alternate.
One eliminates the output columns, on which the model is linear, by a Schur complement.
The other solves for all unknowns jointly by conjugate gradients with a block preconditioner.
Neurons that fit poorly are searched again one at a time,
either because their scale fell into a wrong basin of the one-dimensional fit,
or because the residual is aligned with one of their output columns.

The residual on the held-out points is computed from queries only.
It estimates the error of the jump function of the face, and it tells us when to stop.
It also decides whether a face has to be redone.
The rule was written before any of the redone faces was scored,
but it was applied to six of the seven redone faces only after the first assembly had been scored.
A face is redone from new base points when its held-out residual exceeds $100$ times
that of the best face of its layer.
The redone face replaces the first one only if its held-out residual is lower.

It remains to merge the faces.
All points of a face satisfy $\bm n^\top\bm u=0$,
so one face does not determine the component of an input row along its own normal.
Every expert $e$ lies on the two faces $(e{-}1,e)$ and $(e,e{+}1)$, whose normals differ.
A neuron of expert $e$ appears on both of its faces with the same input row $\bm a_n$.
Its direction on $\Tw$ is known on both faces,
since $\Tw$ is orthogonal to every normal.
We match the neurons of the two faces by this direction.
The match also decides which expert each neuron belongs to.
Of the $2m$ neurons of face $(e,e{+}1)$,
the $m$ that match a neuron of face $(e{-}1,e)$ belong to $e$,
and the $m$ that match a neuron of face $(e{+}1,e{+}2)$ belong to $e+1$.
The sign with which a neuron enters each face then fixes the sign of its output column.
When two neurons of one expert have almost the same direction on $\Tw$,
the match uses the full rows outside the two normals as well.
For example, with $E=8$ expert $3$ lies on the faces $(2,3)$ and $(3,4)$.
Face $(2,3)$ contains $m$ neurons of expert $2$ and $m$ of expert $3$,
and face $(3,4)$ contains $m$ of expert $3$ and $m$ of expert $4$.
The $m$ neurons that appear on both faces belong to expert $3$.
Going around the cycle assigns every neuron of every face.

Each face gives the input rows up to the component along its own normal.
Stacking the two projected estimates and solving by least squares gives the full rows,
since the two normals are not parallel.
The rows $\bm b_n$ and the columns $\bm v_n$ are brought to a common scale by the symmetry
$(\bm b_n,\bm v_n)\mapsto(c\bm b_n,\bm v_n/c)$ and combined in the same way.
Each face also fits its own factor $\kappa$, and the neurons of the face are fitted under it.
In the assembled model the layer uses one factor $\kappa_\ell$,
the median over its $E$ faces.
The spread of the face estimates is a check that uses queries only.

Jumps cannot see one component of the experts.
The selected weights sum to one.
Adding the same function to every expert of a layer therefore changes no jump,
so a neuron that appears with identical parameters in every expert is invisible.
The attack has no step that recovers such a component.
Given a correct match, merging is a linear solve, exact under (M5),
and the resulting experts are determined up to the symmetries of Section~\ref{sec:canonical}
and the invisible common component.

\section{Recovering Attention}
\label{app:attn}
\label{sec:attn}
Sequences with several positions give the value--output maps $\bm U_h$
and the score forms $\bm B_{h,\Delta}$,
and hence also $\bm U^{(\ell)}=\sum_h\bm U^{(\ell)}_h$.
Flattening extends to several positions.
Let all positions be scaled by the same large $\lambda$,
with directions $\hat{\bm x}_t$ of norm $\sqrt d$.
At first order every sublayer at every position reads $\hat{\bm x}_t$,
so $\bm F_1$ at the last position $N$ is
\begin{equation}
  \bm F_1(\hat{\bm x}_{1:N})=\Wbar_U\Bigl(\bm I-\tfrac1d\hat{\bm x}_N\hat{\bm x}_N^\top\Bigr)
  \sum_{\ell=1}^{L}\Bigl[\sum_h\sum_{j\le N}\pi^{(\ell)}_{h,j}\,\bm U^{(\ell)}_h\hat{\bm x}_j+\MoE^{(\ell)}(\hat{\bm x}_N)\Bigr],
  \label{eq:F1multi}
\end{equation}
where $\pi^{(\ell)}_{h,j}$ is the softmax
of the scores $\hat{\bm x}_N^\top\bm B^{(\ell)}_{h,N-j}\hat{\bm x}_j$ over $j$.
The proof is that of Proposition~\ref{prop:flat}, applied to each position.
The MoE of earlier positions enters only at the next order, through their keys and values.

If two sequences end in the same direction,
the MoE at the last position reads the same input in the limit,
so the difference of their $\bm F_1$ contains only attention.
The model has no learned position embeddings,
so the two sequences may have different lengths.
In particular, a sequence compared
with the single last vector $[\hat{\bm x}_N]$ gives a pure attention signal.
This removes all MoE layers at once.
All attention heads of all layers then appear in one sum,
like the neurons of a flattened dense model.

From these contrasts we recover the heads, as the rest of this section describes.
Derivatives with respect to one position of a constant sequence give the value maps of all heads,
weighted by their attention.
Heads that share keys and values give low-rank combinations, which separate the groups.
Within a group, two sequence lengths give a generalized eigenvalue problem that separates the heads
and fixes their scales.
Finite contrasts then give the score forms, and a global fit refines all parameters.
A last probe, at two input scales, assigns each group to its layer.
The repeated-token identity used for learned positions~\cite{kim2026provably,tang2026gpt2}
does not hold under rotary embeddings,
because the same vector at two positions gets two different scores.
Attention with rotary embeddings
has been extracted from dense models~\cite{lin2026deep,chen2026discrete}.
We adapt such methods to grouped keys and values and to the MoE target,
and we do not claim them as a contribution.

The layer order of Section~\ref{sec:order} places the MoE layers at positions $1$ to $L$,
and the attention probe of Section~\ref{app:attn-layers} places the groups at positions $1$ to $L$.
In the architecture, the attention of layer $\ell$ comes before the MoE of layer $\ell$,
so the two orders combine in only one way.

\subsection{Contrasts and Value Maps}
\label{app:attn-values}
The attention step works in the residual coordinates $\Wbar{}_U^{+}\bm F_1$ of Section~\ref{sec:jump}.
For a sequence of directions $\bm X=(\hat{\bm x}_1,\ldots,\hat{\bm x}_N)$, all of norm $\sqrt d$,
we write $\bm\rho(\bm X)=\Wbar{}_U^{+}\bm F_1(\bm X)$ and use the contrast
\begin{equation}
  \bm D(\bm X)=\bm\rho(\bm X)-\bm\rho([\hat{\bm x}_N]).
\end{equation}
By~\eqref{eq:F1multi}, with $\bm q=\hat{\bm x}_N$ and $\bm P_{\bm q}=\bm I-\bm q\bm q^\top/d$,
\begin{equation}
  \bm D(\bm X)=\bm P_{\bm q}\sum_h\Bigl[\sum_{j\le N}\pi_{h,j}(\bm X)\,\bm U_h\hat{\bm x}_j-\bm U_h\bm q\Bigr],
  \label{eq:attcontrast}
\end{equation}
where the sum runs over all heads of all layers.
The score forms factor as $\bm B_{h,\Delta}=\bm A_h^\top\bm R_\Delta\bm C_{g(h)}$,
with a query map $\bm A_h$ and a key map $\bm C_g$ of size $d_h\times d$.
The heads of a group share $\bm C_g$ and the value part of $\bm U_h$.
The contrast~\eqref{eq:attcontrast} contains no MoE parameter and no position embedding.
Each value of $\bm\rho$ is read by extrapolation over a ladder of six scales,
with the sub-ladder test of Section~\ref{sec:float}.

To obtain the value maps, take the constant sequence of length $T$ with every position equal to $\bm q$,
and perturb a position $j<T$ by $\varepsilon\bm e$.
The last position is not perturbed, so the MoE at the last position does not change.
All values are then $\bm U_h\bm q$,
so a change of the attention weights does not change the output to first order,
because the weights sum to one.
Only the value at position $j$ changes, and
\begin{equation}
  \frac{\partial\bm D}{\partial\varepsilon}\Big|_{\varepsilon=0}=\bm P_{\bm q}\sum_h\pi_{h,T,\Delta}(\bm q)\,\bm U_h\bm P_{\bm q}\bm e
  =\bm P_{\bm q}\bm M_{T,\Delta}(\bm q)\bm P_{\bm q}\bm e,
  \qquad\Delta=T-j,
  \label{eq:valfam}
\end{equation}
where $\pi_{h,T,\Delta}(\bm q)$ is the weight
that head $h$ gives to offset $\Delta$ in the constant sequence,
and $\bm M_{T,\Delta}(\bm q)=\sum_h\pi_{h,T,\Delta}(\bm q)\bm U_h$.
The inner projection comes from the normalization of the perturbed position.
We measure the derivative by central differences.

To remove both projections we use the window technique of Section~\ref{sec:window}.
Fix a subspace $\mathcal S$ of small dimension, draw $\bm q$ in $\mathcal S$,
and take $\bm e$ and the readout in $\mathcal S^\perp$.
Since $\mathcal S^\perp\perp\bm q$, both projections act as the identity there,
and~\eqref{eq:valfam} gives the block of $\bm M_{T,\Delta}(\bm q)$ on $\mathcal S^\perp$.
Varying $\bm q$, $T$ and $\Delta$ gives many matrices,
all in the span of the blocks of $\bm U_h$ on $\mathcal S^\perp$.

The heads of a group $g$ share their value map.
Hence every combination $\sum_{h\in g}c_h\bm U_h$ factors through the same $d_h$-dimensional space
and has rank at most $d_h$.
A combination that involves two groups has rank larger than $d_h$ under (M6).
We search the span of the measured matrices for elements of rank $d_h$,
by alternating projections between the span and the matrices of rank $d_h$, from random starts.
Each element found gives the row space of one group,
and the elements of the span whose rows lie in that row space form the subspace of the group,
of dimension equal to its number of heads.

Within a group the heads are separated by their attention weights.
In the constant sequence of length $T$, head $h$ gives offset $\Delta$ the weight
$\pi_{h,T,\Delta}=e^{\sigma_{h,\Delta}}/Z_{h,T}$,
with $\sigma_{h,\Delta}=\bm q^\top\bm B_{h,\Delta}\bm q$
and $Z_{h,T}=\sum_{\Delta'<T}e^{\sigma_{h,\Delta'}}$.
For every $\Delta<T$,
\begin{equation}
  \frac{\pi_{h,T+1,\Delta}}{\pi_{h,T,\Delta}}=\frac{Z_{h,T}}{Z_{h,T+1}}=:\rho_h,
\end{equation}
which does not depend on $\Delta$.
Fix $\bm q$ and a group, and write the coordinates
of the group's measured matrices in a basis of its subspace.
Let $\bm\xi_h$ be the coordinate vector of $\bm U_h$.
The coordinates of $\bm M_{T,\Delta}$ are $\sum_h\pi_{h,T,\Delta}\bm\xi_h$.
Collecting the offsets $\Delta=1,\ldots,T-1$ into columns gives $\bm Y_T=\bm\Xi\bm\Pi_T$,
and the same offsets of the sequence of length $T+1$ give $\bm\Xi\operatorname{diag}(\rho_h)\bm\Pi_T$.
The pencil formed by these two matrices therefore has eigenvalues $\rho_h$
and eigenvectors $\bm\xi_h$.
We use the lengths $T=5$ and $T=6$.
Under (M6) the eigenvalues are distinct, and the eigenvectors give the heads up to scale.
The scale follows from the new offset of the longer sequence.
Its weight is $\pi_{h,T+1,T}=1-\rho_h$, because the weights of a head sum to one,
so the column of offset $T$ in the longer sequence is $\sum_h(1-\rho_h)\bm\xi_h$,
which is linear in the unknown scales.
Repeating the step for several $\bm q$ gives several estimates of each head,
and we average the most consistent ones.

One window gives the block of every $\bm U_h$ on $\mathcal S^\perp$.
We use three windows $\mathcal S_1,\mathcal S_2,\mathcal S_3$ that are mutually orthogonal.
A pair of input and output directions in $\mathcal S_a$
and $\mathcal S_b$ lies in $\mathcal S_c^\perp$
for any $c$ different from $a$ and $b$,
so every block of $\bm U_h$ is seen by some window.
The heads of different windows are matched on the blocks that two windows share,
and the full maps follow by least squares, solved with conjugate gradients.
The agreement on the shared blocks is a check that uses queries only.

\subsection{Score Forms and Refinement}
\label{app:attn-scores}
\label{app:attn-refine}
With all $\bm U_h$ known, the score forms come from finite contrasts.
Take the sequence $[\bm k,\bm q,\ldots,\bm q]$
with one vector $\bm k$ followed by $\Delta$ copies of $\bm q$.
By~\eqref{eq:attcontrast},
\begin{equation}
  \bm D=\bm P_{\bm q}\sum_h p_h\,\bm U_h(\bm k-\bm q),
\end{equation}
where $p_h$ is the weight that head $h$ gives to $\bm k$.
This is linear in the $p_h$, so they follow by least squares under (M7).
The log-odds of $p_h$ equal $\bm q^\top\bm B_{h,\Delta}\bm k$ minus a term
that does not depend on $\bm k$.
For fixed $\bm q$ and $\Delta$ the log-odds are thus affine in $\bm k$,
and a regression over many $\bm k$ gives the vector $\bm B_{h,\Delta}^\top\bm q$.
These vectors lie in the row space of $\bm C_{g(h)}$, which we obtain from them.

The rotary rotation $\bm R_\Delta$ is block diagonal with known frequencies.
For a group $g$, the map that sends the key features at offset $\Delta$ to those at offset $\Delta+\delta$
is $\bm K_\delta=\bm M_g\bm R_\delta\bm M_g^{-1}$ in the coordinates of the row space of $\bm C_g$.
These maps commute for all $\delta$, and their joint eigenvectors give $\bm M_g$
up to one complex scale per frequency block.
This scale is a true symmetry, since it commutes with every $\bm R_\Delta$
and can be moved between $\bm A_h$ and $\bm C_g$.
Alternating least squares, with the removal of outlying samples,
then fits all $\bm A_h$ and $\bm C_g$.

All parameters are then refined together on the contrasts $\bm D(\bm X)$ themselves,
without differentiation,
for random sequences of several lengths and
for the sequences $[\bm k,\bm q,\ldots,\bm q]$ at many offsets.
The model of~\eqref{eq:attcontrast} is fitted by Levenberg--Marquardt
with conjugate gradients on products with the Jacobian.
The parameters are the output and value maps of each head and group, $\bm A_h$ and $\bm C_g$,
with the sharing within groups built in.
A part of the contrasts is held out.
We tried two variants of this fit and chose between them by the held-out residual only.
When the attention weights on the probe inputs are close to uniform,
the initial estimates of heads with small maps are coarse,
and the global refinement does most of the work.

\subsection{Assigning Heads to Layers}
\label{app:attn-layers}
At first order all heads of all layers enter~\eqref{eq:attcontrast} in one sum,
so the layers of the groups come from a second-order effect, as for the MoE layers.
Take the sequence $[\bm x,\bm y,\bm q]$ where $\bm x$ and $\bm q$ are at the large scale $\lambda$
and $\bm y$ is at a finite scale $\lambda_1$.
The residual stream at the position of $\bm y$ then carries, relative to $\lambda_1\bm y$,
the outputs of the sublayers at that position,
and a sublayer of layer $\ell$ sees only those of earlier sublayers.
The coefficient of $1/\lambda_1$ in $\bm\rho$ is
\begin{equation}
  \bm P_{\bm q}\sum_h\bm J_h\,\bm P_{\bm y}\Bigl[\sum_{g'}\theta_{g'g(h)}\,\bm a_{g'}(\bm x,\bm y)+\bm\mu_{g(h)}(\bm y)\Bigr],
  \label{eq:layerprobe}
\end{equation}
where $\bm J_h$ is the Jacobian of the output of head $h$ at the last position
with respect to its input at the position of $\bm y$,
$\bm a_{g'}(\bm x,\bm y)$ is the output of group $g'$ at the position
of $\bm y$ in the sequence $[\bm x,\bm y]$,
and $\bm\mu_g(\bm y)$ collects the MoE outputs at that position that precede group $g$.
The indicator $\theta_{g'g}$ is $1$ if the layer of $g'$ comes before that of $g$ and $0$ otherwise.
The recovered heads give $\bm J_h$ and $\bm a_{g'}$.
The terms $\bm\mu_g$ are unknown but do not depend on $\bm x$.
Expression~\eqref{eq:layerprobe} is therefore linear in all $\theta_{g'g}$ and $\bm\mu_g$,
and varying $\bm x$ for a fixed $\bm y$ gives a linear system
for them, which (M7) asks to be uniquely solvable.
A group in layer $\ell$ has as predecessors all groups of the $\ell-1$ earlier layers,
so its layer is one plus its number of predecessors divided by the number of groups per layer.
The distance of the fitted $\theta_{g'g}$ from $0$ and $1$ is a check that uses queries only.

Together, these steps give the extracted model,
which uses the canonical parameters of Section~\ref{sec:canonical}.
It consists of the readout $\Wbar_U$,
the MoE layers in the recovered order
with routers $\kappa_\ell\bm R^{(\ell)}$ and the merged experts,
and the attention layers with their maps $\bm U_h$, score forms and groups.
All RMSNorm gains are folded, so the extracted model normalizes without gains.
It takes token embeddings as input, which lie before the interface.

\section{From Limits to Float64}
\label{sec:float}

The statements of the previous sections are limits in $\lambda\to\infty$, $\delta\to0$ and $h\to0$.
The attack approximates each limit with finite values,
and this section explains where the resulting errors come from.
The settings are listed in Appendix~\ref{app:settings}.

The extrapolation~\eqref{eq:rich} in $\lambda$ leaves a truncation error of order $\lambda^{-3}$.
It also amplifies rounding.
The logits at scale $\lambda$ are computed
with a relative rounding error near the unit roundoff $u_{64}\approx1.1\times10^{-16}$,
and $\bm G(\lambda)$ multiplies their deviation from $\bm F_0$ by $\lambda$.
So the rounding error of $\bm F_1$ grows like $\lambda u_{64}$,
while the truncation error falls like $\lambda^{-3}$.
Steps that only need the position of a jump, such as the boundary search,
use large $\lambda$.
The expert step takes second differences of $\bm F_1$
and uses smaller $\lambda$ with the three-point combination.
Every extrapolation also assumes that the query stays inside one routing region for all scales used.
Near a boundary this can fail, because the boundary moves by $O(1/\lambda)$ between scales.
The attention step therefore uses a ladder of six scales
and compares the extrapolations of two overlapping sub-ladders.
When they disagree, it repeats the measurement at a larger scale.

Lemma~\ref{lem:jump} is a limit $\delta\to0$ on the boundary at $\lambda=\infty$.
The attack reads a jump at a point $\bm u$ of the face from four side points $\bm u\pm\delta\bm n$
and $\bm u\pm2\delta\bm n$,
extrapolating each side linearly to the face,
\begin{equation}
  \widehat{\Delta\bm F_1}=\bigl[2\bm F_1(\bm u+\delta\bm n)-\bm F_1(\bm u+2\delta\bm n)\bigr]
  -\bigl[2\bm F_1(\bm u-\delta\bm n)-\bm F_1(\bm u-2\delta\bm n)\bigr].
  \label{eq:jumpread}
\end{equation}
For a smooth function $g$,
the linear extrapolation gives $g(0)-g''(0)\delta^2+O(\delta^3)$ from either side.
The smooth parts of all other layers are the same function on both sides,
so their $\delta^2$ terms cancel and they contribute $O(\delta^3)$.
The terms of layer $\ell$ are different functions on the two sides.
They leave a bias of order $\delta^2$ times the second normal derivative of the jump.
The parameter $\delta$ cannot be made arbitrarily small.
At finite $\lambda$ the true boundary is displaced from the face
by $O(1/\lambda)$, by Lemma~\ref{lem:order},
and all four side points must lie on the correct side of it at every scale used.
So $\delta$ must be large compared with this displacement,
and the side points must keep away from all other boundaries.
The refinement removes points whose side points come close to another boundary.

The central differences of Section~\ref{sec:separate} have a truncation error of order $h^2$,
and the combination of the steps $h$ and $2h$ reduces it to order $h^4$.
Their noise is the noise of the jump divided by $h^2$.
A large $h$ also moves the queries further from the base point.
Since the window is orthogonal to every router, this never crosses a boundary,
but it does change the routing weights through $\|\bm t\|^2$, which Lemma~\ref{lem:window} accounts for.
We chose $h$ before the main run by a pilot on one base point,
comparing the second differences at $h$ and $2h$ along random window directions.
The pilot uses queries only.

The error of the recovered parameters has the following sources.
The errors of the window step enter the directions on $\Tw$ directly.
The components outside the window come from fewer and noisier measurements,
which is why the second window and the refinement improve them.
After the refinement, the error of a face is set by the accuracy of the jumps~\eqref{eq:jumpread}
and by the number of points on the face.
The held-out residual measures it,
and the agreement of two faces on a shared expert is a second check.

Every step of the attack has a check that uses queries only.
The hyperplane fits have a ratio of singular values,
the layers have a rank and a count of triangles,
and the layer order has the transitivity of its tournament.
The window step has the dimension of $\mathcal H$ and the residual of every rank-one solution.
Each face has a held-out residual, the factors $\kappa$ of the faces of a layer should agree,
and the two faces of an expert should agree on its rows.
For attention, the three windows must agree on their overlaps,
and the extrapolation in $\lambda$ has its sub-ladder test.
None of these checks needs the true weights.

\section{Experiments}
\label{sec:eval}

\subsection{Setup}
\label{sec:protocol}
Our target is tiny-mixtral-30m~\cite{axolotl2026tinymixtral},
a public trained model with the Mixtral architecture.
It has $4$ layers, $d=256$, $8$ query heads in $2$ groups,
$8$ experts per layer with top-2 routing, $512$ SwiGLU neurons per expert
and an untied vocabulary of $32{,}000$ tokens.
We evaluate it in float64 from its stored bfloat16 weights.
Its perplexity is $33.3$ on the TinyStories validation set~\cite{eldan2023tinystories}
and $116.5$ on WikiText-103~\cite{merity2017pointer}.
All its RMSNorm gains are exactly one.

The extraction code calls the target only through the interface of Section~\ref{sec:attacker}.
The true weights are used only for scoring, and numbers computed with them are \emph{rehearsal numbers}.
All parameter errors and all comparisons with the original model in this section are of this kind.
The method was developed on this model,
and Appendix~\ref{app:protocol} records how the reported runs relate to that development.
Parameter errors are relative, after fixing the symmetries of Section~\ref{sec:canonical}.
For the model we report the relative logit error $\|\hat F-F\|/\|F\|$,
next-token agreement and perplexity, with both models fed the true token embeddings.
All experiments ran on CPUs.
The settings of each step are listed in Appendix~\ref{app:settings}.

\subsection{Recovered Parameters}
\label{sec:eval-jump}
\label{sec:eval-router}
\label{sec:eval-experts}
\label{sec:eval-attn}
\begin{figure}[t]
\centering
\includegraphics[width=\textwidth]{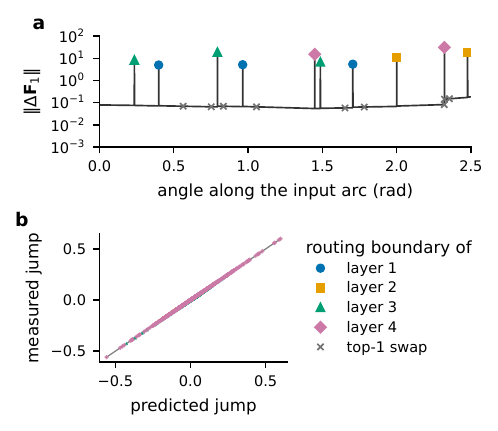}
\caption{Routing jumps of tiny-mixtral-30m.
(a)~Change of $\bm F_1$ between neighboring points of a great-circle arc.
(b)~Jumps read from the logits against the prediction of Lemma~\ref{lem:jump},
for $400$ logit coordinates of each jump.
Crosses mark points where two selected experts only exchange their ranks, which gives no jump.
The boundaries and the prediction use the true weights.}
\label{fig:teaser}
\end{figure}

Figure~\ref{fig:teaser} checks Lemma~\ref{lem:jump} along one random great-circle arc.
The coefficient $\bm F_1$ jumps at ten boundaries, at least two in each layer,
and is smooth elsewhere.
The measured jumps match the lemma with a median relative difference of $5.6\times10^{-7}$.
Where two selected experts only exchange their ranks,
the measured jump is at the level of the finite-difference noise.
For Lemma~\ref{lem:order}, at $11$ of $12$ points located on first-layer boundaries with queries only,
$\lambda$ times the displacement of a boundary is constant to four digits for $\lambda=10^3$ to $10^7$.
At the twelfth, the bisection reached another boundary.

The readout is recovered to a relative error of about $10^{-13}$.
The boundary search found $113$ hyperplanes.
One fit its points poorly and was discarded, and the other $112$ fall into $28$ per layer,
so every layer shows all pairs of its experts.
All layers, labels and signs are correct,
the router rows have a relative error of $1.6$ to $1.8\times10^{-11}$,
and the top-2 sets agree on all of $20{,}000$ random inputs in every layer.
The layer order is correct.
In all six pairs of layers the six comparisons agree,
and the step of the later boundary exceeds that
of the earlier one by a factor of at least $1.7\times10^{7}$.

On every face the measured Hessians span a space of dimension $2{,}049=2\cdot2m+1$,
as Section~\ref{sec:separate} predicts.
The final model contains all $16{,}384$ expert neurons, each matched across its two faces.
Seven of the $32$ faces were redone by the redo rule of Section~\ref{sec:refine},
some of them after an earlier assembly had been scored (Appendix~\ref{app:protocol}).
Table~\ref{tab:moelayers} gives the error of the assembled MoE of each layer.

\begin{table}[t]
\centering
\small
\setlength{\tabcolsep}{6pt}
\caption{Relative error of the assembled MoE of each layer on $4{,}000$ random inputs of unit root mean square.}
\begin{tabular}{@{}lccc@{}}
\toprule
Layer (rehearsal) & Median & 99th percentile & Maximum\\
\midrule
1 & $4.0\times10^{-6}$ & $7.2\times10^{-6}$ & $2.4\times10^{-5}$\\
2 & $3.9\times10^{-5}$ & $1.2\times10^{-4}$ & $2.2\times10^{-4}$\\
3 & $3.7\times10^{-5}$ & $1.5\times10^{-4}$ & $3.6\times10^{-4}$\\
4 & $1.3\times10^{-4}$ & $1.0\times10^{-3}$ & $2.6\times10^{-3}$\\
\bottomrule
\end{tabular}
\label{tab:moelayers}
\end{table}

For attention, the maps $\bm U_h$ have a median relative error
of $6.6\times10^{-4}$ and a maximum of $6.3\times10^{-3}$.
All $8$ groups and their layers are correct.
The score forms have a median error of $1.3\times10^{-3}$ at offset $0$
and $4.1\times10^{-3}$ at offset $256$,
and rise to $1.8\times10^{-2}$ and $4.2\times10^{-2}$ at offsets $1{,}024$ and $2{,}047$.
The text evaluations use windows of at most $256$ tokens.

\subsection{The Extracted Model on Text}
\label{sec:eval-text}
On $100{,}352$ positions of the TinyStories validation set, in $392$ windows of $256$ tokens,
the extracted model and the original predict the same next token at $99.803\%$ of positions.
The perplexity is $33.314$ for the extracted model and $33.320$ for the original.
On TinyStories the relative logit error has median $4.9\times10^{-4}$ and maximum $0.275$.
In a separate test on $129{,}280$ inputs,
every error above $10^{-2}$ came with a change of the selected experts.
Table~\ref{tab:corpora} gives four corpora.
Along $256$-token continuations generated by the original from $192$ real prompts,
the next token agrees at $99.90\%$, $99.81\%$ and $99.79\%$
of steps before the text first repeats an $8$-gram,
for greedy decoding and temperatures $0.7$ and $1.0$,
and at $99.974\%$, $99.825\%$ and $99.788\%$ of all steps.

\begin{table}[t]
\centering
\small
\setlength{\tabcolsep}{5pt}
\caption{Next-token agreement and perplexity on four corpora of real text.}
\begin{tabular}{@{}lccc@{}}
\toprule
Corpus, $20{,}480$ positions (rehearsal) & Top-1 agreement & \multicolumn{2}{c}{Perplexity}\\
\cmidrule(l){3-4}
 & & original & extracted\\
\midrule
TinyStories & $99.80\%$ & $33.740$ & $33.732$\\
WikiText-103 & $99.81\%$ & $116.498$ & $116.488$\\
IMDB reviews~\cite{maas2011imdb} & $99.82\%$ & $96.065$ & $96.067$\\
Python standard library & $99.70\%$ & $96.224$ & $96.224$\\
\bottomrule
\end{tabular}
\label{tab:corpora}
\end{table}

Table~\ref{tab:budget} puts one kind of extracted component at a time into the true model.
On real token embeddings almost all the error comes from attention.
The routers and the readout are close to exact.

\begin{table}[t]
\centering
\small
\setlength{\tabcolsep}{4pt}
\caption{Median relative logit error with one kind of component extracted and the rest true.
The first two columns use random Gaussian inputs with root mean square $0.50$.
The last uses embeddings of random token ids.}
\begin{tabular}{@{}lccc@{}}
\toprule
Extracted components (rehearsal) & 1 position & 16 positions & Token embeddings\\
\midrule
All & $4.3\times10^{-5}$ & $1.4\times10^{-4}$ & $4.1\times10^{-4}$\\
Attention only & $3.1\times10^{-5}$ & $1.3\times10^{-4}$ & $4.1\times10^{-4}$\\
Experts only & $2.5\times10^{-5}$ & $1.7\times10^{-5}$ & $1.2\times10^{-5}$\\
Routers only & $4.3\times10^{-8}$ & $5.1\times10^{-8}$ & $1.2\times10^{-7}$\\
Readout only & $7.5\times10^{-14}$ & $7.2\times10^{-14}$ & $9.6\times10^{-14}$\\
\bottomrule
\end{tabular}
\label{tab:budget}
\end{table}

The extraction used about $6.9\times10^{8}$ queries in total, including the redone faces
but not one aborted attention run whose count was lost,
and about $5.4\times10^{8}$ for the parts that enter the final model,
of which about $1.66\times10^7$ per face for the experts and $1.5\times10^6$ for attention.
The router, layers and layer order took about $4.1\times10^6$.
The whole extraction took about $25$ hours of wall-clock time on CPUs,
with several processes in parallel.

\FloatBarrier
\section{Related Work}
\label{sec:related}

Cryptanalytic attacks locate the kinks
of ReLU networks~\cite{carlini2020cryptanalytic,rolnick2020reverse,canales2024polynomial},
also from hard labels~\cite{chen2024hard,carlini2025polynomial}, faster~\cite{foerster2024beyond}
and end to end in deep networks~\cite{liu2026navigating}.
They have been extended to other activations~\cite{asselineau2026nonlinear}
and to vector outputs, where the Jacobian difference across a kink has rank one~\cite{abad2026beyond}.
Fixed-point arithmetic in private inference opens a further attack surface~\cite{zhang2026ppml}.
A kink is a discontinuity of the derivative.
A routing switch is a jump of the function itself, and it isolates the difference of two experts.
We also search for rank-one matrices, but in the second derivatives of a routing jump.

For Transformers, Carlini et al.\ recover the output projection
of production models up to a linear map~\cite{carlini2024stealing},
and Finlayson et al.\ recover its image and the hidden size~\cite{finlayson2024logits}.
Attention layers~\cite{chen2025provably,bhattamishra2026provably,kim2026provably,wang2026multihead,zhang2027hessian},
GLU blocks~\cite{shi2026glu} and single Transformer blocks~\cite{zheng2026single}
have been learned or extracted in isolation.
Shi and Fu separate the two input rows of a GLU neuron from curvature
and from queries at $\bm x$ and $-\bm x$, with direct access to the block~\cite{shi2026glu}.
We see such neurons only through a routing jump.
Whole dense Transformers have been extracted through the residual stream~\cite{lin2026deep,shen2026pythia},
through logits~\cite{tang2026gpt2} and from discrete tokens~\cite{chen2026discrete}.
Most neurons of Pythia-14M have also been recovered from its logits~\cite{shen2026pythia}
and in half precision~\cite{zheng2026fp16}.
Konda shows that, for generic parameters, dense LLaMA-style decoders
are identifiable up to a gauge group~\cite{konda2026identifiability}.

For mixtures of experts, Zhang et al.\ introduce switching points for MoE networks with ReLU experts
and recover routers of four types with their gating parameters~\cite{zhang2026moe}.
We take from them the switching-point jump, the reconstruction of the router from triangles,
and the observation that the scale of the scores can be recovered.
We extend them to a Transformer with attention, a residual stream, RMSNorm and SwiGLU experts,
observed only through its logits.
Routing decisions have also been observed through side channels to infer user inputs~\cite{yona2024stealing,ding2025moecho},
and there is work on hiding them~\cite{fu2026omoe,yao2026price}.
Statistical estimation of gated mixtures from samples~\cite{nguyen2024statistical}
is a different problem from recovering parameters with chosen queries.
Model stealing by training a copy of the behavior~\cite{tramer2016stealing,orekondy2019knockoff}
does not recover the parameters.

\section{Discussion and Conclusion}
\label{sec:limits}

The attack needs continuous inputs after the embedding layer, at large norms, and logits in float64.
Each restriction of this interface affects a different step.
Without continuous inputs the attacker cannot scale the input, so flattening does not occur.
Dense decoders have been attacked from discrete tokens~\cite{chen2026discrete},
and for MoE models this case is open.
The MoE steps query at root mean square $10^3$ to $10^7$,
far above real embeddings at $0.031$, and we have not studied attacks at bounded scale.
Reading $\bm F_1$ subtracts logit vectors that agree to several digits,
and the window Hessians take second differences of them.
Attacks on dense Transformers succeed in float32~\cite{shen2026pythia},
and in half precision with larger errors~\cite{zheng2026single,zheng2026fp16},
and quantized networks have been extracted without float64~\cite{ayma2026quantized}.
We have not measured which of our steps fails first at lower precision.
With $K<d$ log-probabilities per response, one response gives too few coordinates for the readout step,
although an interface with a logit bias lets an attacker assemble full logit vectors~\cite{carlini2024stealing},
so this restriction helps only without such a bias.
Rounding the logits may stop the steps at large $\lambda$,
but we have not evaluated adaptive attacks against it.
The defense of Kurian and Aysu~\cite{kurian2025train} and its break~\cite{wu2026breaking}
show that such an evaluation is needed,
and a masking defense against cryptanalytic extraction~\cite{li2026normaljet}
has not been studied for routed models.

Our only target is a small public model, and the extraction is approximate,
with the main error in attention.
The attack assumes that one score selects and weights the experts.
It does not cover routers with a selection bias, shared experts, top-1 routing or other routing rules.
Components common to all experts of a layer are not recovered,
and the uniqueness of the rank-one matrices, (M4), is an assumption.
All gains of tiny-mixtral-30m are one, so the folding of gains is not tested in our experiment.

\label{sec:conclusion}
At a large input scale, a routing switch of one layer exposes the difference of two of its experts,
separated from the rest of the model.
This turns the extraction of the experts
of a multi-layer MoE Transformer into many small dense problems,
one per routing boundary.
For the model we study, sparse routing does not prevent extraction
through an interface that accepts input embeddings and returns float64 logits.
Whether it protects the parameters behind a more restricted interface remains open.

\bibliographystyle{splncs04}
\bibliography{references}

\appendix

\section{Assumptions}
\label{app:assumptions}
\label{sec:assumptions}
The steps rely on the following conditions on the target.
\begin{description}
\item[(M1)]
The folded readout $\Wbar_U$ has full column rank $d$,
and so has the submatrix of the logit coordinates that later steps read.
\item[(M2)]
The routers are in general position.
For every layer and every pair of experts,
the set of inputs where the pair holds ranks $k$ and $k+1$
contains an open piece of a hyperplane.
The two experts differ on it, so the jump is nonzero.
The normal spaces $\mathcal P_\ell$ of different layers are linearly independent,
so that their sum is direct, which needs $L(E-1)\le d$.
At a crossing of boundaries of layers $\ell'<\ell$,
the step of Lemma~\ref{lem:order} is not identically zero.
\item[(M3)]
On every face, the window Hessians measured at the base points span the space $\mathcal H$
of Section~\ref{sec:separate}.
\item[(M4)]
The space $\mathcal H$ contains no rank-one matrix other than the multiples
of the matrices $\bm a^{\Tw}_n\bm a^{\Tw\top}_n$ of its neurons.
\item[(M5)]
The linear systems that give the row components outside the window, the output columns,
and the merged rows of an expert have unique solutions.
\item[(M6)]
For attention, every combination of the value maps of two different key--value groups
has rank larger than $d_h$,
and within one group the ratios $\rho_h$ of Section~\ref{app:attn-values} are distinct.
The attention weights at the probed lengths separate the heads of a group,
which needs at least as many offsets as heads per group and attention that is not uniform.
\item[(M7)]
The linear systems that give the weights of the heads in Section~\ref{app:attn-scores}
and the precedence of the groups in Section~\ref{app:attn-layers} have unique solutions,
which needs $LH\le d$.
\end{description}

Conditions (M1), (M2), (M3), (M5), (M6) and (M7) are rank, separation and uniqueness conditions.
Each is the non-vanishing of an analytic function of the parameters and base points,
so it holds in general position as soon as it holds at one point,
given the dimension conditions they state and enough base points, offsets and lengths.
Our experiment satisfies them numerically.
A failure of any of them shows from queries as a rank deficiency,
a missing boundary or a large residual.

Condition (M4) is of a different kind.
It plays the role of the uniqueness assumption
of the window method for GELU neurons~\cite{tang2026gpt2}.
By Proposition~\ref{prop:count}, a space of dimension $D\ge q(q-1)/2+2$
has a complexification that contains infinitely many rank-one matrices,
so the window must keep $D$ below this bound.
A generic linear space of dimension $D\le q(q-1)/2$ contains no rank-one matrix at all.
The space $\mathcal H$, however, is spanned by matrices of a special form
and contains the rank-one matrices of the neurons by construction,
so this generic statement does not apply to it, and we do not prove (M4).
A spurious rank-one solution returned by the search
would in general match no neuron of the adjacent face,
so the merge of Section~\ref{sec:merge} detects it from queries.
This checks the consequence of (M4) that matters for the attack, not (M4) itself.

\section{How the Reported Results Were Obtained}
\label{app:protocol}
The method was developed on tiny-mixtral-30m itself,
and some design choices were informed by comparisons with its true weights during development.
The reported attention numbers come from a final run with a new random seed after the code was frozen.
Changes during that run fixed memory and speed problems
and chose between two refinement variants by the held-out residual,
all before the run was scored.
It did not read the true weights and was scored once.
For the experts, the redo rule was written before any of the redone faces was scored.
Seven of the $32$ faces exceeded it and were redone once from new base points,
one before the first assembly and six after the first assembly had been scored.
After the second assembly had been scored, the weakest
of these faces was redone once more with another seed.
A third seed for this face finished after the final assembly had been scored.
Its residual is slightly lower, and we did not use it.
For every face, the version used in the final assembly was chosen by the held-out residual alone,
and the reported numbers are for the final assembly.
The query count of Section~\ref{sec:eval} includes all redone faces,
but not one aborted attention run whose count was lost.

\section{Settings Used in the Experiments}
\label{app:settings}
Table~\ref{tab:settings} lists the settings for tiny-mixtral-30m.

\begin{table}[h]
\centering
\small
\setlength{\tabcolsep}{4pt}
\caption{Settings on tiny-mixtral-30m.}
\begin{tabular}{@{}>{\raggedright\arraybackslash}p{0.24\textwidth}>{\raggedright\arraybackslash}p{0.70\textwidth}@{}}
\toprule
Step & Setting\\
\midrule
Readout & $\lambda=10^6$ and $2\cdot10^6$; later steps read $512$ logits (attention: $1{,}024$)\\
Boundaries & $\lambda=10^5$ for arcs, $10^6$ and $10^7$ for crossings; hyperplane fit accepted below $10^{-6}$\\
Layer order & $\lambda=10^5$; six crossings per pair of layers\\
Window & $q=128$, $\dim\mathcal P=28$, $127$ readout directions\\
Base points & $20$ per face, margin at least $3\times10^{-3}$\\
Hessians & step $h=0.12$ and $2h$; $\lambda=10^3$, $2\cdot10^3$, $4\cdot10^3$\\
Span estimate & largest singular value ratio between ranks $1{,}500$ and $2{,}600$\\
Rank-one search & batches of $512$ starts; residual below $10^{-3}$; duplicates at $|\cos|>0.999$\\
Second window & $100$ directions outside the first, $28$ shared; match at $|\cos|>0.9999$\\
Jumps & side points at $\pm\delta,\pm2\delta$ with $\delta=2\times10^{-4}\|\bm u\|$; $12$ queries per jump\\
Refinement & $18{,}000$ points per face, $10\%$ held out; margin filter at $6\times10^{-4}$\\
Attention & $\lambda=10^3$ to $3.2\cdot10^4$\\
\bottomrule
\end{tabular}
\label{tab:settings}
\end{table}

For the refinement on jumps, two Gauss--Newton solvers alternate.
One eliminates the output columns by a Schur complement.
The other solves jointly for the input-row components and output columns
by conjugate gradients with a block-Jacobi preconditioner.
Points whose initial residual exceeds eight times the median are dropped,
neurons with a fit cost above ten times the median or an unusually large coefficient are searched again,
and a dense Levenberg--Marquardt step treats a few neurons that remain badly fitted.

\end{document}